\documentclass[twocolumn]{llncs}
\usepackage[T1]{fontenc}
\usepackage{graphicx}
\usepackage{todonotes}
\usepackage{nicematrix}
\usepackage{tabularray}
\usepackage[margin=2cm]{geometry} 
\usepackage{url}

\begin{document}
\title{Privacy Analysis of Smart Security Cameras on Android and iOS Platforms}


\author{Scott Harper\inst{1} \and
Ehsan Toreini\inst{1} \and
Maryam Mehrnezhad\inst{2}}

\authorrunning{S. Harper et al.}

\institute{University of Surrey, Guildford, UK 
\email{scott.harper4598@outlook.com, toreini@gmail.com}
\and
Royal Holloway University of London, Egham, UK
\email{Maryam.Mehrnezhad@rhul.ac.uk}}

\maketitle              

\begin{abstract}
We analyse popular smart security cameras and hubs to see how they handle user data, using Android vs iOS. We find variances in how permissions are handled and the number of third parties communicated with. We discuss the need for stronger enforcement of privacy-preserving design practices across platforms to protect users.
\end{abstract}

\section{Introduction}
The number of IoT devices in our homes has continued to grow as they branch out into new domains of household technologies. 
Example devices are Ring Spotlight camera, Nest security camera, Amazon Echo smart speaker, and Nest Hub Max smart display (Table \ref{tab:Devices}). People adopt these technologies as they seek convenience and efficiency, and to simplify their day-to-day tasks. Smarter homes mean more sensors, leading to increased personal data collection. More home data creates greater risks, offering attackers richer information to exploit. 
Each new device added to a network introduces potential vulnerabilities. Previous IoT research has explored security and privacy in various areas such as smart buildings \cite{harper2022user}, IP cameras \cite{ng2025security}, animal technologies, and smart homes \cite{acar2020peek,varmarken2020tv,mandalari2023protected,iqbal2023tracking}. 

This paper focuses on smart hubs and cameras due to their ability to send live video. Smart cameras are purchased to provide additional security for the user's home. 
Studying these systems is important since these shared home environments can present uneven power dynamics with vulnerable user groups who may be more impacted by privacy vulnerabilities. Though often purchased for a sense of security, these devices introduce risks that may leave their users vulnerable, i.e., the recent hacking of IP cameras in South Korea\footnote{bbc.co.uk/news/articles/cj01q6p7ndlo}. We study this potential trade-off between home security and the user's privacy, through analysing the data communicated via these devices and their apps.

\textbf{Contributions: }We analysed Google, Amazon, and Ring camera devices, which capture video inside and outside homes (Table \ref{tab:Devices}). We simulated typical user actions in a smart home environment, conducting static, dynamic/network traffic, and privacy notice analyses on the devices and their companion apps. Beyond our Android app analysis, we analysed an iOS device using Apple's Security Research Device2 and Frida3, performing static and dynamic analysis. This maps the dangerous Android permissions to iOS's protected resources for direct comparison of privacy practices across platforms. Finally, we examine privacy notices to assess user awareness of data collection and sharing. Throughout, we explore the implications for indirect users/bystanders within homes, such as children, the elderly, or women, whose data may be collected by devices controlled by others, raising significant concerns about safety and agency.

\section{Background and Related Work}\label{sec:background}
Smart home attacks target devices, networks, and users through various sophisticated vectors. Research demonstrates that machine learning can profile device states and user activities with over 90\% accuracy \cite{acar2020peek}, while laser-based signal injection can remotely command voice assistants to bypass security features like smart locks \cite{sugawara2020light}. Furthermore, tools such as Ettercap enable sniffing and man-in-the-middle attacks on IoT devices used within homes, allowing attackers to intercept network communications for further exploitation \cite{sharma2022preserving}.

Smart home devices are frequently subject to invasive tracking and privacy breaches, often involving microphone and camera surveillance for personal or pet monitoring. Research indicates that Amazon smart speakers collect interaction data for both first-party and third-party use to profile user interests for targeted advertising \cite{iqbal2023tracking}. Similarly, an analysis of Roku and Amazon Fire TV apps revealed widespread data sharing with third-party tracking ecosystems \cite{varmarken2020tv}. While some IoT devices show improvements in encrypting personally identifiable information (PII), significant data leakage still occurs through third-party communications \cite{ren2019information}. Furthermore, automated testing on IoT platforms suggests that even devices with integrated safeguards remain vulnerable to inherent privacy risks and external threats \cite{mandalari2023protected}.

\begin{table*}[t]
    \scriptsize
    \centering
    \hspace*{-1.5cm}
    \begin{tabular}{|c|c|c|c|}
        \hline
        \textbf{Device}&\textbf{Supported Connectivity Types}&\textbf{Features}&\textbf{Image}\\\hline
         Ring Spotlight Cam& 802.11 b/g/n WiFi 2.4GHz Pro Battery&Mobile OS supported&\raisebox{-.85\height}[0pt][0pt]{\includegraphics[height=3.75\normalbaselineskip]{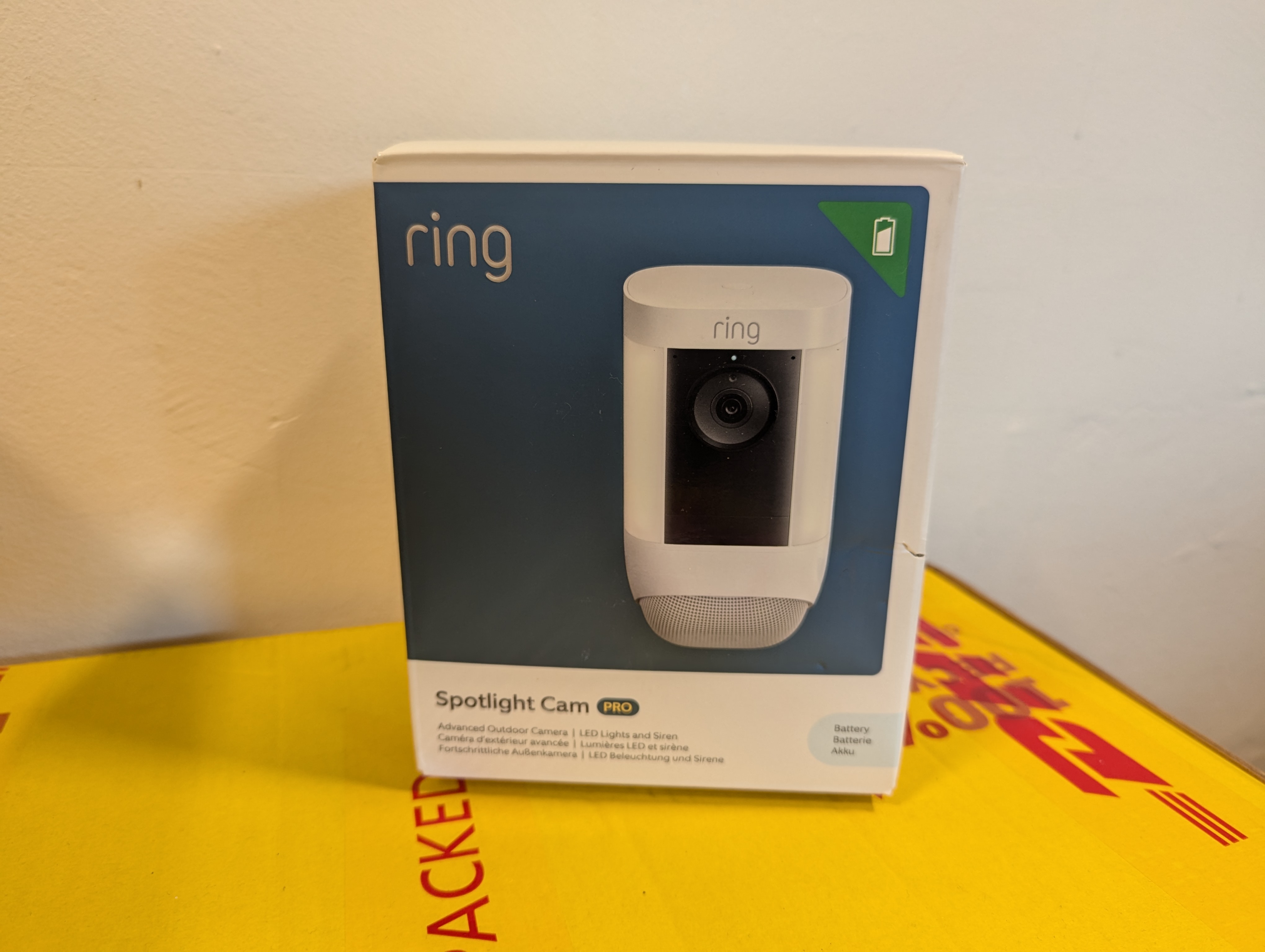}}\\
         &BLE used for initial device configuration&Supports IFTTT applets&\\
         &&Two-way audio \& Motion detection&\\
         &&HDR video \& night vision&\\
            \hline
         Nest Security Camera&802.11 a/b/g/n/ac (2.4 GHz/ 5 GHz) WiFi&Event-based recording&\raisebox{-.85\height}[0pt][0pt]{\includegraphics[height=3.75\normalbaselineskip]{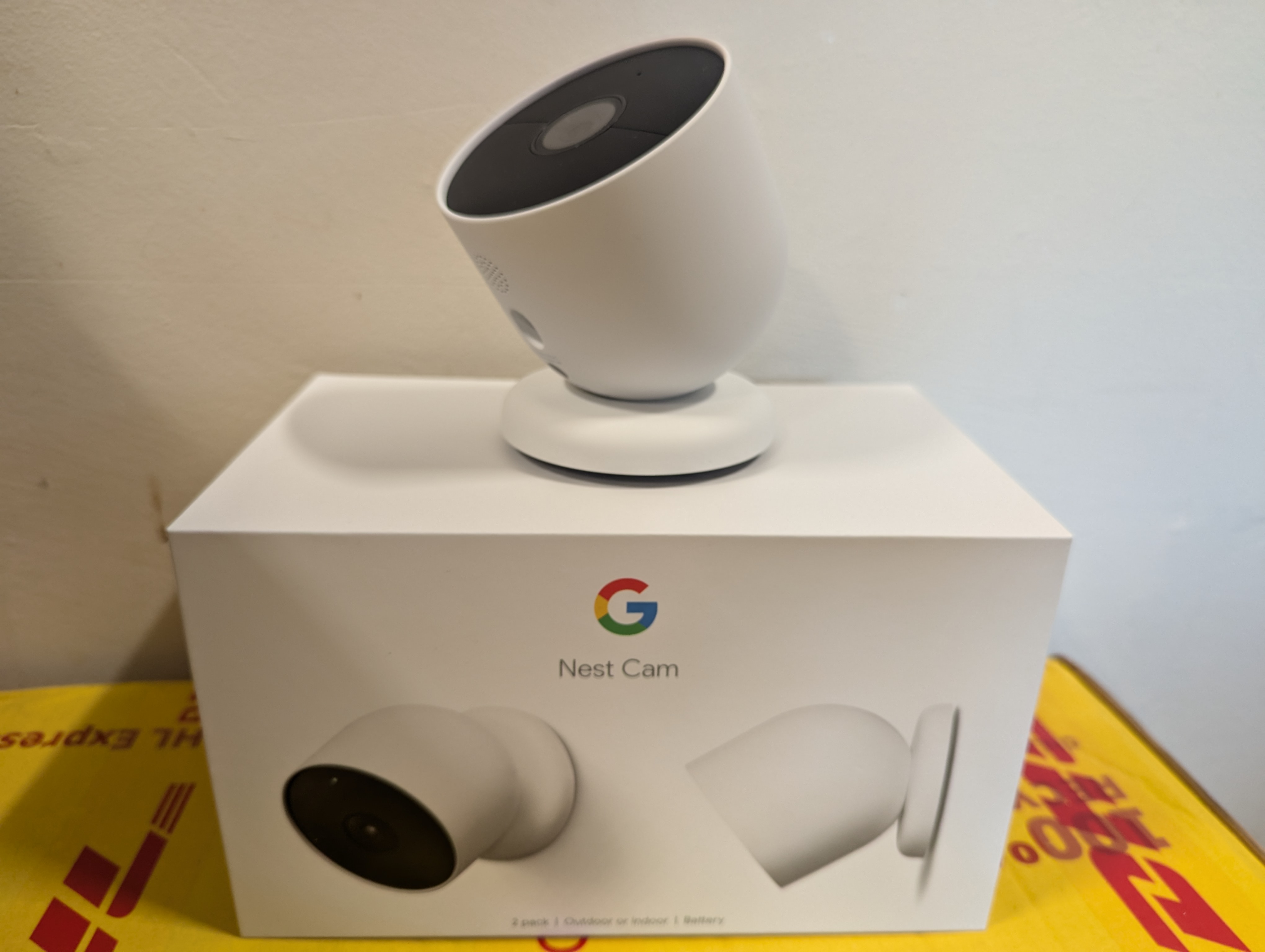}}\\
         Indoor or Outdoor&BLE&HDR video \& night vision&\\
         (Google)&WEP,WPA,WPA2,WPA3&3 hour event video history (up to 60 hours)&\\
         &&24/7 livestreaming&\\
            \hline
         Amazon Echo 5&WiFi 2.4 - 5GHz, 802.11 a/b/g/n/ac&Integrated Alexa Assistant&\raisebox{-.85\height}[0pt][0pt]{\includegraphics[height=3.75\normalbaselineskip]{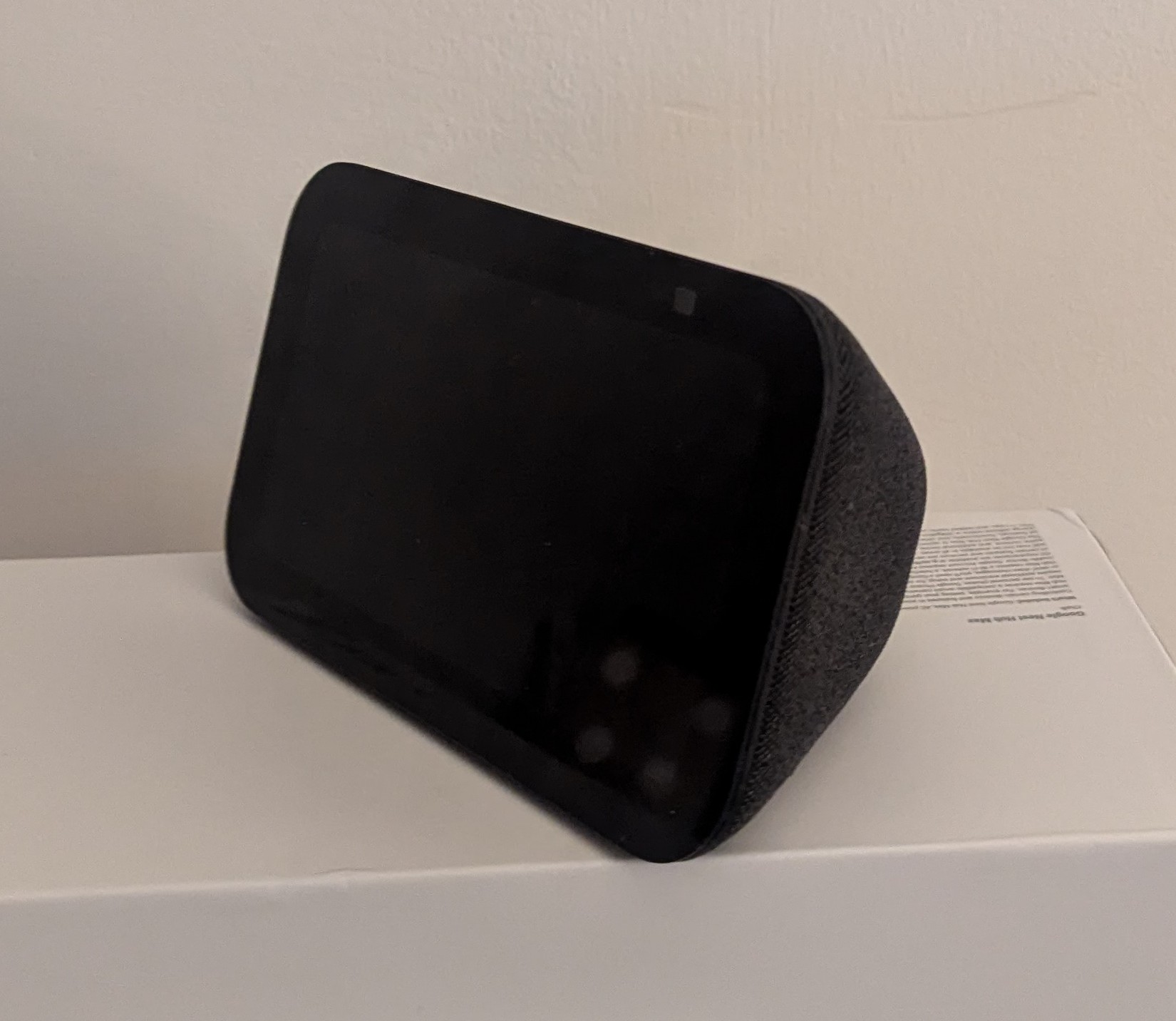}}\\
         3rd Generation&Bluetooth \& BLE&Camera&\\
          Smart Speaker&Zigbee 802.15.4&Microphone&\\
         &Matter&&\\
            \hline
         Nest Hub Max&802.11 b/g/n/ac (2.4 GHz/ 5 GHz) WiFi&Soli sensor for MotionSense&\raisebox{-.85\height}[0pt][0pt]{\includegraphics[height=3.75\normalbaselineskip]{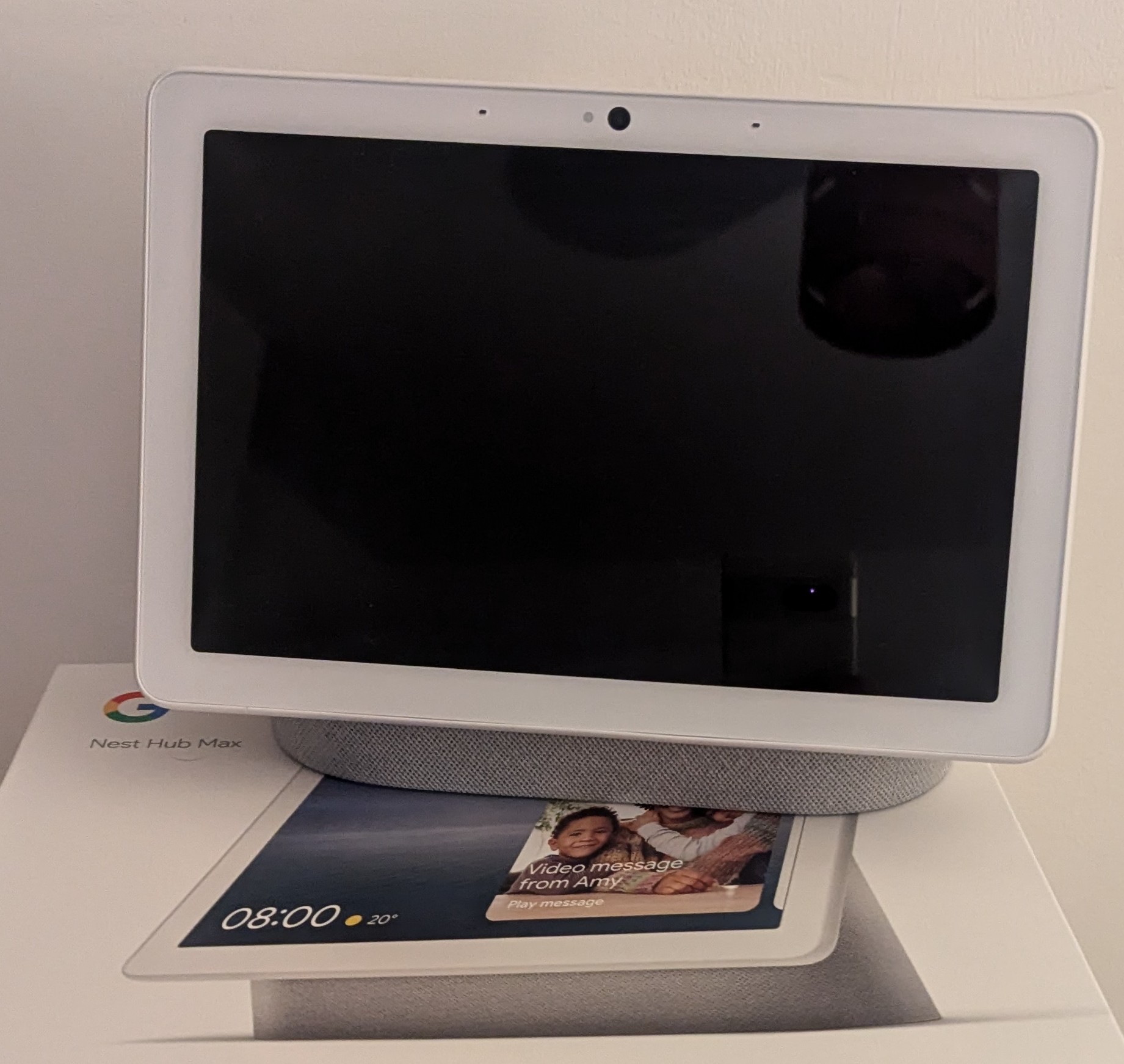}}\\
         Smart Display&Bluetooth 5.0&Ambient EQ light sensor&\\
         (Google)&802.15.4 (at 2.4 GHz) Thread&Temperature sensor&\\
         &&Chromecast built in&\\
        \hline
    \end{tabular}
    \caption{An overview of the smart, camera-enabled devices studied within this paper. Column one gives the device name, including the specific version and iteration of the devices. Column two covers the supported connectivity types of each device, highlighting the range of options available to these devices. Column 3 shows some of the additional features for interactivity or that may be of concern for those using these systems within their homes. Column 4 provides a reference image of each of the devices used within the study.}
    \label{tab:Devices}
    \vspace*{-2.5\baselineskip}
\end{table*}
Research utilising Shodan and ChatGPT has highlighted the ease of accessing public IP cameras, many of which are located in private homes and offices \cite{ng2025security}. Critical vulnerabilities in "spy cameras" further exacerbate these risks, as an attacker can completely hijack a device and view its live feed using only a serial number \cite{herodotou2023spying}. Beyond technical flaws, user perception studies show significant privacy anxiety; employees in smart buildings expressed concerns about being recorded \cite{harper2022user}, while domestic childcare workers reported higher levels of distress regarding camera-enabled devices compared to other IoT tech \cite{abu2024they}. Here, a clear difference was found between the views of the workers (visitors to the household) and the parents, with the parents being unaware of potential concerns the workers may hold. 

Many smart home devices are connected to a smartphone through a proprietary app on a phone. Companion apps are developed as a control centre for the device or a proxy for a better user experience; however, they introduce further privacy and security concerns. For instance, these apps request various permissions from smartphones to access details such as GPS location, sensor information and more. 
These platforms differ greatly, including how they request permissions and the implementation of tracking prevention mechanisms. iOS introduced the \emph{``Do Not Track''} feature to block 3rd party tracking requests and view the apps requesting to track you. This is not present on Android.
These apps also need to comply with regional privacy regulations, for instance, the EU zone is regulated by the GDPR and has more restrictions on unauthorised data collection from the users.

Investigating the compliance of apps with the GDPR and the ePrivacy Directive requirements on valid consent, past work has used Wireshark and Ettercap \cite{paci2023comprehensive}. Their results show that none of the studied apps comply with the focused regulations, with over half contacting 3rd party tracker domains without the consent of the user.
In one of few studies looking at iOS privacy, the work of Kollnig et al. compares this against Android \cite{kollnig2021iphones}, through the use of tools such as Frida and mitmproxy. They observe that across both platforms, many of the studied apps violate UK, EU, and US privacy laws through actions such as not gaining user consent before sharing data with 3rd parties.

Our work looks at smart cameras, which have previously been underexplored. We additionally perform our research on the iOS platform, enabling the comparison between Android and iOS privacy and tracking practices, which again has been understudied due to iOS security restrictions. 

\section{Methodology}
\label{sec:methodology}
These experiments were completed in Jan 2025.

\subsection{Smart Home Devices and Mobile Platforms}
\textbf{Tested Devices}: We focus on smart hubs and cameras due to their ability to send live video. 
We look to study this potential trade-off between security and the user's privacy, through analysing the data communicated via these devices and their apps. As smart home technology expands, hubs like the Amazon Echo and Nest Hub Max serve as central connectors. Often equipped with cameras and placed in high-traffic areas, these devices represent a key segment of smart home video surveillance.

These specific devices and apps are chosen for their significant number of users, being developed by household names. Their apps have an incredibly high number of downloads (500M+ Google Home, 100M+ Alexa, 10M+ Ring), reflecting the privacy of a great number of individuals who use these systems. Given the use of these devices in shared environments, the number of users impacted is likely even larger. In shared homes, privacy leaks disproportionately threaten vulnerable users and those subject to uneven power dynamics. This work aims to empower these individuals and all smart home users. 

\textbf{Android vs iOS}: We analysed privacy practices across Android and iOS ecosystems using dedicated testbeds. For Android, we used a Google Pixel 6 Pro (ver14), stripped of all non-essential apps. For iOS, we used an Apple Security Research Device (iPhone 14 Pro), which allowed us to bypass standard security restrictions using tools like Frida for deeper analysis.

\textbf{Smart Home Setup}: Our smart home setup consists of two different camera devices (Ring Camera and Google Nest Camera) and two hub devices (Google Nest Hub and Amazon Echo), as seen in Table \ref{tab:Devices}. We communicate with these devices via the phones specified above. During our initial setup of these devices, we make note of how they are communicating, with the connection being made over WiFi via the corresponding company's servers.

\textbf{Permissions and Advertising and Tracking Services}:\label{sec:permissions}
As part of this static analysis, we see how many permissions the apps request and determine the safety of these permissions as stated by Google, making note of the number of `dangerous' permissions requested by an app. Dangerous permissions provide an app with ``additional access to restricted data or let your app perform restricted actions that more substantially affect the system and other apps''\footnote{developer.android.com/guide/topics/permissions/overview}. Many of these permissions can access private user data, with this possibly also including sensitive data, e.g. location, camera, or microphone data. These permissions should be limited to protect user privacy.

Permissions function differently on iOS; Apps instead state the `protected resources' that they would like to access\footnote{developer.apple.com/documentation/bundleresources\\/information\_property\_list/app\_services}. These protected resources are not ranked as dangerous as with the Android permissions so we compare the list of protected resources to the list of dangerous permissions for Android, matching those that are accessing the same features within the phone. This list is then used to identify the number of dangerous permissions requested on the iOS apps (Table \ref{tab:PermissionMapping}). The static analysis and comparison of these environments took place in November 2024.

Next, we look for the advertising and tracking services that these apps communicate with. 
The information collected by these services includes information about the person, how they use the app, or information on the phone itself. According to the GDPR, the information about a person that is distributed to 3rd parties should be limited where possible to protect the user's privacy. Apps must obtain effective and actionable consent from users before this.

\textbf{Static Analysis on Apple}:\label{sec:appleStatic}
We use Frida, a tool that enables the runtime injection of scripts and is enabled on the SRD. This allowed us to inject a JavaScript script to report back the permissions being requested by an app. We used an iPhone Security Research Device (SRD), a modified version of the iPhone that bypasses security features and enables tools to be run on the device. Otherwise, this would not have been possible without iOS jailbreaking, which has several complex issues, including legal and ethical considerations. 
 
Running Frida involved connecting the SRD to a MacBook and interacting with the SRD via the provided directories and commands. From this we were able to return a list of all running applications and their process IDs. We then use this ID as an argument in a piece of JavaScript code that pulls information about the app (based on this \footnote{codeshare.frida.re/@interference-security/ios-app-static-analysis}). We used a modified Frida script on the iOS Security Research Device to log requested protected resources, the iOS equivalent of Android permissions (e.g., camera or location). We updated the script to include modern resources missing from older versions, allowing us to accurately capture all privacy calls within the apps' code and output them to a text file.

iOS does not have a classification of dangerous resources, like found for Android apps. To classify these protected resource requests as dangerous, we first search through the list of Android permissions \footnote{developer.android.com/reference/android/Manifest.permission}, creating a list of the dangerous permissions. We then compare all of these Android dangerous permissions with all iOS protected resources, matching all corresponding permissions/resources. 

\textbf{Static Analysis on Android}:\label{sec:androidStatic}
We use Exodus Privacy, which performs a static analysis of the app's code. This system uses its established list of known tracking services and looks for the presence of these within the app's code\footnote{exodus-privacy.eu.org/en/post/exodus\_static\_analysis}.
Exodus Privacy allows for the input of an app name to check if the app has already been studied. If so, the trackers and permissions can simply be viewed. We checked over these given results, noting the number of permissions and tracking services.

\begin{figure*}
    \centering
    \hspace*{-2cm}
    \includegraphics[scale=.24]{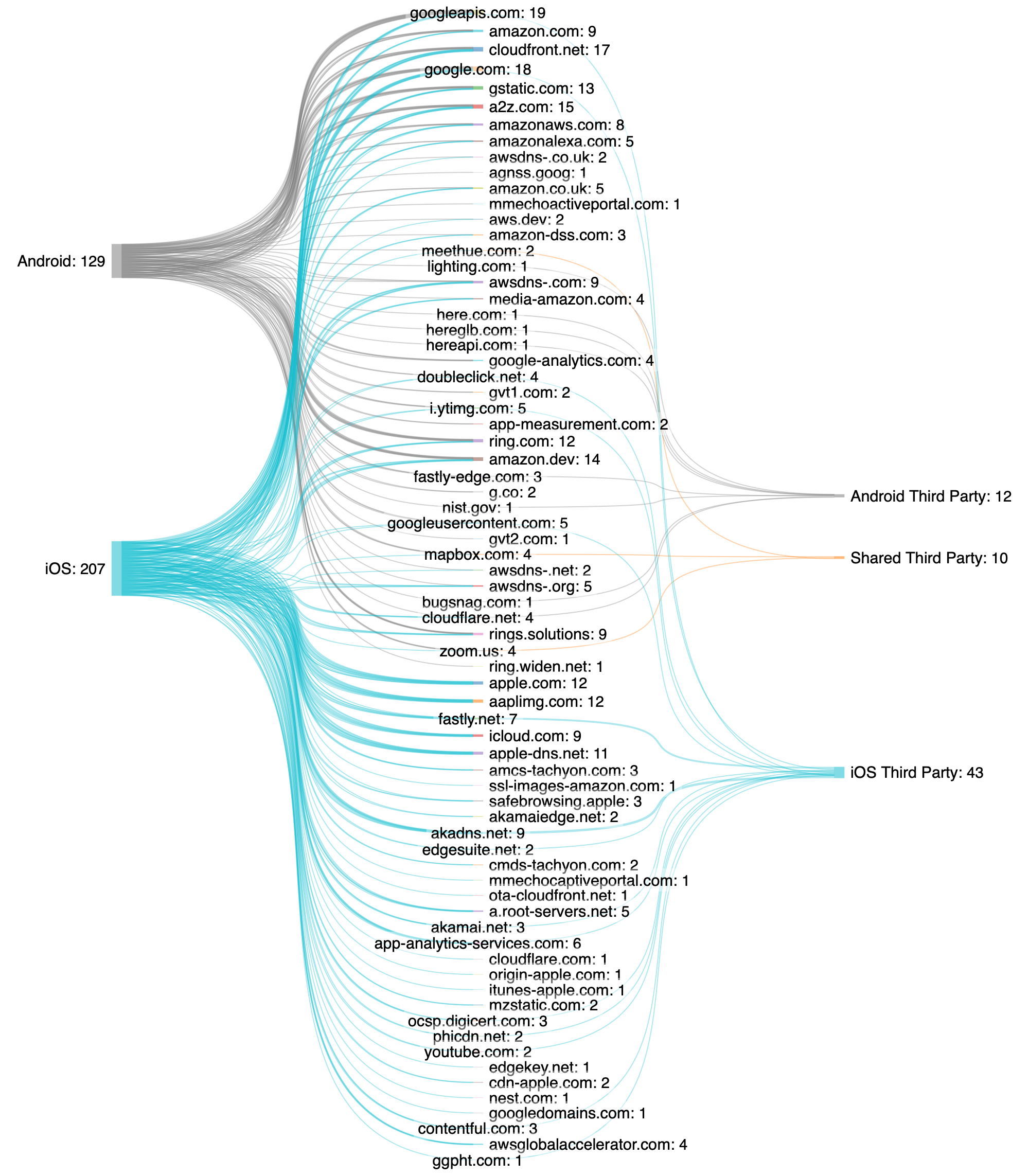}
    \caption{All contacted domains by the two platforms. Additionally highlights the suspected 3rd parties (left of the middle column). The numbers per domain refer to the number of scenarios in which contact with the domain was attempted. Grey lines refer to communication from our experiments with the Android device, blue refers to those from the iOS device. Lines from the left cover the general communications of the mobile platforms, whereas those on the right show the communications specifically with third-party services.}
    \label{fig:SankeyEttercap}
\end{figure*}

\subsection{Dynamic Analysis}\label{sec:dynamic}
\textbf{iOS Crypto Call Analysis:}
Between September and October 2024, we used Frida on iOS to monitor cryptographic function calls over 10-minute sessions. This process captured destination URLs in a text file, allowing us to identify third-party domains and tracking services contacted upon app launch. While Exodus Privacy provided these tracking insights for Android, this crypto analysis served as the functional equivalent for the iOS platform.

\textbf{Ettercap Analysis:}
To capture the network traffic, we created a wireless access point setup to connect only the device being analysed. This allows for only network communications from the studied device to be captured. For this setup, we used the Alpha USB Adapter AWUS1900 WiFi adapter. We used a Kali environment with alterations to the network configurations to run the WiFi adapter as an access point.

Using Ettercap\footnote{ettercap-project.org}, we performed Man-in-the-Middle (MITM) sniffing on a WiFi hotspot to capture .pcap files of app and IoT device traffic. We executed specific actions: (1) opening and logging into the app, (2) viewing device settings, (3) viewing account settings, (4) viewing the connected IoT devices' video history, and (5) drop-in/ two-way video for the hub devices, to ensure full data capture. For the IoT devices, we captured the communications made when they performed their video call functions and when interacting with the device settings, repeated for each system. Each action was performed within a 10-minute window.
We then analysed the outputted .pcap files in Wireshark to identify unique third-party domains and tracking services contacted during operation. 

\subsection{Privacy Notice Analysis}
We analysed privacy policy presentation, user interaction, and opt-out transparency by resetting a Pixel 6 Pro and performing fresh app installations. We documented the account creation process, specifically evaluating if policy links were prominently displayed (size and positioning) and if the consent mechanisms met GDPR standards\footnote{gdpr-info.eu/issues/consent}.

We also test how easy it is for users to re-review the privacy policy in-app and interact with the settings that give them control over their data. By ease, we mean the number of clicks required by the user, demonstrating whether any of these options are hidden away from the user \cite{mehrnezhad2021can}. Both of these experiments took place in February 2025.

\subsection{Limitations}
We obtained ethical approval from our institution's committee before data collection, ensuring no sensitive or personal data was gathered during our experiments. We performed a cross-platform analysis on Android and iOS, mitigating slight methodological differences thanks to our access to an Apple Security Research Device.
Analysing modern mobile systems, especially iOS, is challenging due to evolving OS security. To reflect real-world end-user scenarios, we used different tools like Ettercap, limiting us to capturing only encrypted packets. While providing a realistic view of communication patterns, this approach prevented us from inspecting the actual data content, allowing us to see who was being communicated with, but not what was being sent.


\section{Results}
\subsection{Static Analysis Results}
\textbf{Android:}
From our analysis of the Android apps, using Exodus, we identified the number of permissions being requested and the tracking services being contacted, according to what is present within the code of the apps. The Alexa app had by far the most permission requests (58) and the most dangerous permission requests (20), with around double that of the other apps in both cases. Ring, the other Amazon-associated device, had the second most requested permissions at 35, with 12 of these being classified as `dangerous'. The Google devices' app then followed, with 28 permission requests for the Google Home app, with 9 of these being dangerous.

\textbf{iOS:} The utilised Frida script highlighted those resources being requested when the app is opened, through analysis of the code, equivalent to the findings from Exodus. Similar amounts of resources were being requested across the 3 apps, with Google Home having the most (16), then Alexa (14), and Ring (13).


In total, there are 42 Android dangerous permissions, including access to media and external storage. On iOS, there are 53 protected resources, with these being categorised differently to Android, resulting in different amounts of classified permissions/resources. For example, on Android, there are four location-based dangerous permissions (ACCESS\_BACKGROUND\_LOCATION, ACCESS\_COARSE\_LOCATION, ACCESS\_FINE\\\_LOCATION, ACCESS\_MEDIA\_LOCATION), whereas on iOS their four location-based protected resources are: NSLocationAlwaysAndWhenInUseUsageDescription, NSLocation\\UsageDescription, NSLocationWhenInUseUsageDescription, NSLocationTemporaryUsage, DescriptionDictionary. 23 dangerous iOS permissions were identified, as seen in Table \ref{tab:PermissionMapping}. This dangerous permissions list was used to classify those identified protected resource requests. From this, we find similar amounts across the apps.
\subsection{Dynamic Analysis Results}
We captured the communications made between the mobile devices running the apps and the smart home devices.



\begin{table*}
    \hspace*{-.75cm}
    \centering
    \includegraphics[scale=.7]{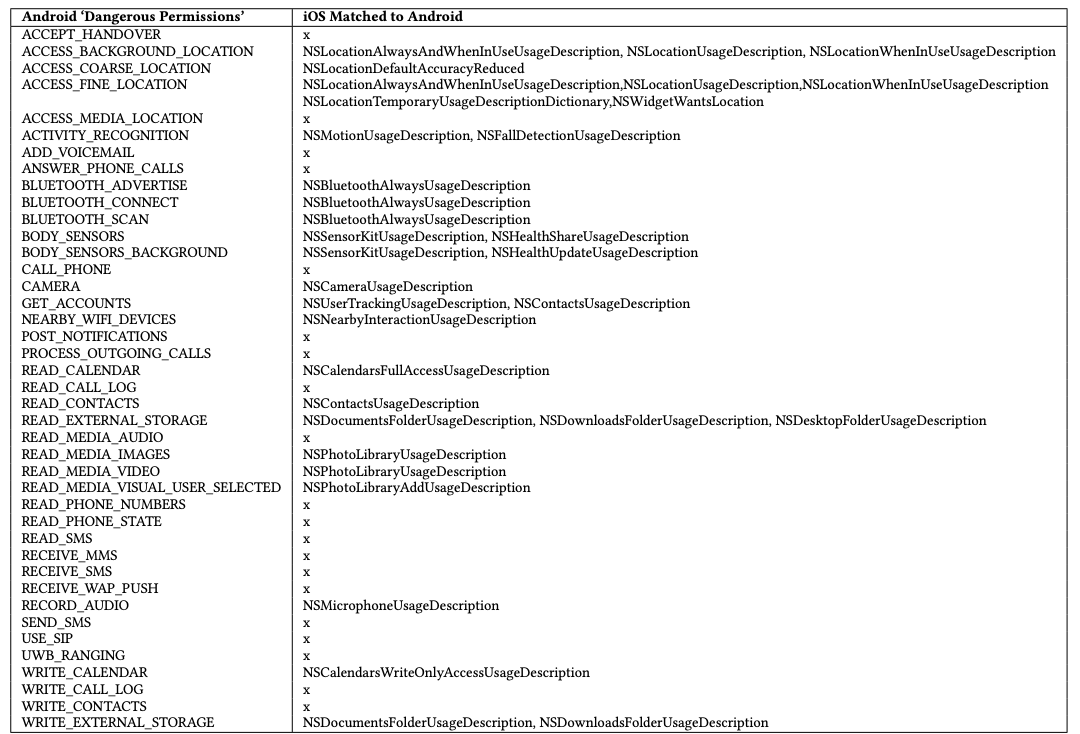}
    \caption{A direct comparison of Android permissions against the protected resources of iOS. Here we strictly compare the dangerous of permissions of Android to allow for matching, and therefore identifying, those protected resources that should be deemed as ‘dangerous’. Our comparisons here highlight fundamental differences in how the permissions are structure/handled within the different environments. Android breaks a lot of the permission areas into different levels of granularity, limiting what the data might be used for. iOS instead deals with things such as location and Bluetooth by focusing on when and how long it may be used for.}
\label{tab:PermissionMapping}
\vspace{-.5cm}
\end{table*}
\textbf{Ettercap Results}: Here, we review the identified number of instances of these systems communicating with 3rd parties. We first do a full breakdown per platform (Android and iOS), detailing some of the unexpected 3rd parties. We then cover the average values per app and per scenario. 
As seen in Figure \ref{fig:SankeyEttercap}, a total of 71 unique domains were contacted by the Android and iOS platforms during our experiments. Counting each time they appear during an experiment (not multiple times per experiment), we see that the domains were contacted a total of 336 times. There were 75 instances of a suspected third party being contacted, with Google domains counting as a third party on iOS when interacting with the Amazon-based systems. All unique domains contacted can be seen in Table \ref{fig:SankeyEttercap}, highlighting platform differences.

\textit{Android:}
In total, we identified 19 instances of communications with 3rd parties in 13 capture sessions, with an instance referring to one or multiple unique communication attempts to a third party within a session. This results in communications with 1.46 3rd parties per capture session.
Only 3 of the capture sessions did not include any communications with 3rd parties, these being the opening of the Google Home and Alexa apps, as well as an attempt to connect the Ring camera to its corresponding app.

\textit{iOS:}
We identified 47 instances of a 3rd party being communicated with over the 14 capture sessions. Only one of these capture sessions did not include communications with any 3rd parties (viewing Google Home's device settings section). Similar to Android, the majority of 3rd parties contacted were performance-related. Our analysis showed that such performance logging practices were more prevalent in iOS compared to Android. In addition to these, we identified communication attempts with Google and Google-related services, even for the non-Google-related apps. The user of an iOS device may not be aware of communications with Google services.
As seen in Figure \ref{fig:SankeyEttercap}, there were three 3rd party domains contacted by both platforms, across 10 instances: \textit{mapbox.com}, \textit{meethue.com}, and \textit{zoom.us}.

\textit{Apps: }
Looking at the apps and the number of instances of contacting 3rd parties can give us an understanding of whether a specific system is more prone to this practice. The Ring app resulted in the most, with an average of 2.63. This is followed very closely by the Alexa app, with an average of 2.57. Lastly, the Google Home app had an average of 2.11 instances.

\textit{Different Scenarios: } Through measuring these communications whilst completing a range of set actions, we can compare the number of 3rd parties contacted during different scenarios. Accessing the Account settings resulted in the most instances of 3rd parties being communicated with, at an average of 3.67. This is followed by Device Settings (2.71), Open and Login (2), Call/Camera View (1.56), and lastly Basic Interaction (0.33). Basic Interaction refers to starting up and navigating the hub devices without accessing the settings.

\textbf{iOS Crypto Call Analysis}
Here are the results of our additional dynamic analysis on the iOS device using Frida to capture crypto function calls.

\textit{Google Home:}
We only identify two domains being contacted by the app when the app is opened, with these being \textit{google.com} and \textit{googleapis.com}, both of which are Google-owned.

\textit{Alexa:}
We identify four different domains being contacted when the app is opened. These are \textit{amazonaws.com}, \textit{a2z.com}, \textit{amazon.co.uk}, and \textit{cloudfront.net}. None of these are 3rd parties, with Cloudfront being an Amazon-owned service.

\textit{Ring:}
The app was observed to have attempted communications with three different domains. These being \textit{ring.com}, \textit{ring.core.apps.logs}, and \textit{contentful.com}. The first two are first-party domains; however, \textit{contentful.com} is a 3rd party domain, used to aid in performance.


\subsection{Privacy Notice Analysis Results}
\textbf{Privacy Notice Display} In this section, we cover how the privacy policy/notice is displayed to the user during account creation and the options provided to them.

\textit{Google Home:}
When opening the app, we are given the option to select a Google account already associated with the app to log in with, or to add a different email/account. \textit{Option 1} - When selecting to log in to an already linked account, there is a section of text at the bottom of the screen mentioning the privacy policy. This text is smaller than the rest of the text on the screen. \textit{Option 2} - When adding a different email/account, there is a separate screen after adding the user's password that is exclusively about the terms of service and privacy policy. On this screen, the text is regularly sized, providing links to the app's ToS, Google  Play ToS, and Google's privacy policy. The only option on this screen is to agree.

\textit{Alexa:}
On the opening screen, when it asks for the email/phone number, or to make a new account, the app displays ``By continuing, you agree to Amazon's \textit{Conditions of Use} and \textit{Privacy Notice}'', where the italicised text are links. There is no button to explicitly agree to this statement. When creating an account, the follow-up screen repeats the same message in a smaller font. Following this, the user is presented with a screen focused on the Terms of Use, with links to learn more about the privacy policies, etc. This screen features a nearly identical message as before, with even smaller text again, but specifies that clicking the ``Agree and Continue'' button agrees to the ToS and privacy policy. Then, on a screen confirming the user's name ``By tapping ``Agree and Continue, '' you agree to the \textit{Alexa Terms of Use} and \textit{all the terms found here}''. In all of these screens, no alternative button/option is provided to the user, allowing them to disagree.

\textit{Ring:}
When creating a new account, after supplying the desired email, the user is taken to a screen to enter their password. Below the title text of this screen (asking for a password to be entered), the following text can be seen ``By continuing, I agree to Ring's \textit{Terms of Service}. See Ring's \textit{Privacy Notice} for additional information''. Where the italicised text are links to the ToS and privacy policy. The user is only able to implicitly consent when they add their password.

\textbf{Ease of In-app Access} Here, we cover the ease for a user to alter their privacy settings or revisit the privacy policy. As discussed in the work of Soe et al., hiding these options behind a larger number of clicks may hinder a user's ability to utilise these privacy-preserving options \cite{soe2020circumvention}.

\textit{Google Home:}
It takes two clicks from the user to access the privacy settings. From here, they can: remove saved WiFi and home address, view and delete home activity, and manage Google Assistant data.
An additional click on the ``Your data in the Assistant'' option provides the user options to disable personalised ads or listen to and delete audio activity captured by Google Assistant. 
To view the privacy policy again, it takes two clicks. From here, they can also view the terms of service and explanations of the privacy policy. However, we saw no option within the app to rescind consent to the privacy policy.

\textit{Alexa:}
It takes two clicks to reach the Alexa Privacy part of the app. From here, the options available to the user are clearly laid out, including options to review and delete the voice history, detected sounds, smart home device history, and activity history. This screen also links to sections managing the skill permissions, ad preferences, and Alexa device data. Here, the user can specify what types of data 3rd party skills may use, reset advertising IDs, and alter how long recordings should be saved. There are also links to the privacy notice and other privacy-related information on this screen.

\textit{Ring:}
From the starting screen, it takes one click to view the event history, which may also be deleted here. It takes two clicks to reach the control centre, where the user can manage their data (request a copy or delete; 4 clicks in total each), or to opt out of sharing with 3rd parties. 
It takes 3 clicks to delete a location, and it also takes 3 clicks to revisit the privacy notice or terms of service.

\section{Cross Comparisons}
\subsection{Permissions vs Platforms}
Our static analysis experiments using Exodus and Frida identified the permissions requested by the apps associated with our devices. All apps requested access to the coarse and fine location, scan for and connect to Bluetooth devices, access to the Android device's camera, record audio, and write to external storage. 
Google Home, which had the lowest number of dangerous permission requests, did not request access to any of the read permissions, such as READ\_CONTACTS or READ\_EXTERNAL\_STORAGE, which were requested by both of the other apps, and it also did not request access to background location. The Alexa app requested many additional dangerous permissions, including ACCESS\_MEDIA\_LOCATION, as well as reading, receiving and sending SMS and MMS. It additionally requested permissions for answering phone calls and Bluetooth advertising. The Ring app was the only app to request the ability to write to the user's contacts. 
For iOS, the resources requested were largely similar across the apps, with the Google Home app requesting 2 additional calendar-based resources. The Alexa app requested access to motion-based resources, and Ring requested access to the user's photo library.

In general, we can conclude that the number of protected resource requests is significantly lower in iOS than the number of permissions requested on Android. This may be due to how the permissions/resources are structured, for example, Android specifies access to location according to the accuracy, e.g. coarse and fine, whereas iOS defines access to location purely on when/how often it is being accessed.
This observation is clear in Alexa and Ring, the two Amazon-related services. Alexa, in particular, shows a significant decrease across platforms, going from 20 dangerous permission requests on Android to 8 on iOS. Google Home, however, maintains the same level of dangerous permissions across both platforms.
In our mapping of dangerous permissions (Android) to protected resources (iOS), we see multiple differences in how the platforms view these (Table \ref{tab:PermissionMapping}). Many of the dangerous permissions do not have a clear direct counterpart on iOS, possibly due to being included within another resource or not requiring permission to access. Android appears to be more specific about the actual sensor or device data being requested, whereas iOS focuses more on how often the resource would be accessed.

Privacy policies across all apps were unclear and lacked direct consent mechanisms, often relying on small text and implicit agreements. While Google Home offered a dedicated information page, it provided no option to decline or later rescind consent. In contrast, Alexa offered some 3rd party data limitations, and Ring allowed personal data deletion. Interestingly, these findings contradict the apps' tracker and permission requests, with Google Home providing no user control options.

\subsection{3rd party Domains vs Platforms}
In dynamic analysis, we observe the associated apps communicating with many 3rd party domains. The majority of them were performance-related services, e.g. fastly.net, or functional, such as mapbox.com (maps). 
Meethue and lighting.com were contacted when accessing the `Device Settings' in the Alexa app. Meethue relates to PhilipsHue, the smart bulb by Philips. We hypothesise this is related to changing the light-related settings for the Amazon Echo. It is unclear why a 3rd party connection is required to alter the lights within the Amazon device. Lighting.com is owned by the company `Salesforce' who provide ``applications focused on sales, customer service, marketing automation, e-commerce, analytics, artificial intelligence, and application development''\footnote{salesforce.com/uk/products/what-is-salesforce}. Alexa additionally contacted the services related to HERE Global B.V. when editing the Account settings, a mapping and satnav-related company. The Ring app on Android contacted zoom.us when accessing the account settings and attempting to view the video history. It is unclear what Zoom's relation to Ring is and why they would be contacted during these user actions.
For iOS, both the Alexa and Ring apps attempted communications with Google-related domains (not a first party in this case). We also observed communications with meethue.com, again when accessing device settings. When accessing the account settings for the Ring app, we observed communication attempts with youtube.com, which were not present in the Android experiments and had no reference in the app.

iOS apps contacted nearly two additional 3rd party domains per scenario that we completed. One possible increase for this is the communications between the iOS device and Google-related domains when interacting with Amazon-related services. However, as seen in Figure \ref{fig:SankeyEttercap}, the iOS platform contacted far more domains in general (78 more instances than Android, with 17 more unique domains). The domains include multiple Apple-related ones, domains related to the app in use, e.g. \textit{amcs-tachyon.com} (Amazon-related), and 3rd parties, e.g. \textit{akamai.net}. Interestingly, despite the existence of the \textit{`Do not Track'} feature on iOS, this did not pop up for the studied apps. This feature gives the user the option to stop the specific app from tracking the user and to revisit their selection within the Privacy and Security settings on their iPhone. By not displaying this to the user, it indicates that the apps are not planning on tracking the user.  
Features like this must be properly enforced for them to be effective in protecting user privacy and to keep them in control of their data.

\subsection{Devices vs Scenarios}
Accessing the account settings on one of the apps or devices resulted in the most attempts to contact a 3rd party domain. This was followed by accessing the device settings in these systems. These actions involved actively changing aspects of the account or device settings, with some actions seemingly requiring contact with 3rd parties to control aspects of the device (e.g. meethue.com for Alexa). These settings can contain the user's name, contact details, and location, as well as when devices are `armed'.
Out of the app interactions, the call/camera view features had the fewest number of attempts to contact 3rd parties. Given that users have been shown to have particular concerns over camera data, e.g. \cite{harper2022user,abu2024they}, this is promising. The contacted 3rd party domains are mostly performance-aiding services. However, we did find attempts to contact Vimeo and an Adobe-related ad domain  ``omtrdc.net'' during a call between the Android phone and the Alexa Echo.
Consequently, there are differences in how the platforms handle the user's privacy, with variances in how the permissions are handled and significantly different amounts of 3rd party communications being identified. These findings highlight the need for better-enforced design standards that can enable a more universal and understandable privacy experience for end users. 
Camera-enabled smart home devices, while enhancing safety, can be misused for domestic violence and surveillance, particularly harming vulnerable individuals like the elderly and children. These groups face heightened risks and lack control over data collection, a problem exacerbated by inconsistent data handling practices.

\subsection{Comparisons to Related Work}
The iOS platform was likely to contact around two additional 3rd parties per interaction, but generally requested fewer dangerous permissions. This is comparable to the findings in the work of Kollnig et al. \cite{kollnig2021iphones}, where they observed fewer permissions being requested by the iOS equivalent apps. They also find that the iOS apps communicate with more 3rd party domains, including a large amount to Google. Their work also finds that cross-platform apps (such as those in this study) tend towards a higher number of tracking services. The findings of Varmarken et al. \cite{varmarken2020tv} found that 60\% of the apps on smart TVs only contact a handful of tracking services, which is in line with our findings of a small number of 3rd parties being contacted by the systems per experiment, with only a few being non-performance-related.  
The level of privacy needed for smart TV data may be seen as lower than that of camera-enabled devices, resulting in a higher number of tracking services that they identified. Iqbal et al.'s in-depth look into the Alexa skills identified 12 different 3rd party domains contacted during the use of these skills \cite{iqbal2023tracking}. We did identify some similar findings, also observing communications to the 3rd party domain \textit{meethue.com}. In our study, we find several attempts to contact 3rd parties through simpler actions without any additional software downloaded.
When revisiting the same security and privacy analysis methodologies used in past work, adjustments were needed to the toolsets used. Past workarounds for certificate management updates result in a device far behind the current versions used in the real world. In this study, we make use of Ettercap for these reasons and focus on the analysis of encrypted packets. Future studies, using similar methods to this work, should look to study further devices and brands to gain a more generalisable understanding of the privacy of smart cameras.

\section{Conclusion}
The rapid growth of IoT and smart homes, especially camera devices, demands a critical look at inherent privacy trade-offs. Increasingly interconnected homes lead to more sensitive data and a wider attack surface, posing significant risks, especially for vulnerable users in shared environments. In this work, we focus on smart home cameras by analysing data flows and privacy notices. Our findings highlight differences across the mobile platforms -Android and iOS, leaving users with varied privacy experiences. These include differences in the number of 3rd party domains contacted, with our iOS device contacting significantly more. And also, differences in the handling of permissions, with the apps typically requesting more 'dangerous' permissions on Android. We also show that different actions performed with these devices and their apps result in similar variances in 3rd party communications. We argue that there is a need for a balanced approach that prioritises user privacy alongside the convenience and security offered by smart home tech, ensuring that the benefits of these devices do not come at the cost of fundamental rights and personal safety.

\begin{credits}
\subsubsection{\ackname} This work was supported by Apple's Security Research Device Programme\footnote{security.apple.com/research-device}. 

\subsubsection{\discintname}
The authors have no competing interests to declare that are
relevant to the content of this article.

\end{credits}
%
%
%
\bibliographystyle{splncs04}
\bibliography{bib}
%





\end{document}